%% file: main.tex
\pdfoutput=1
\documentclass[letterpaper,twocolumn,10pt]{article}
\usepackage{usenix-2020-09}
\usepackage{amssymb}
\usepackage{pifont}
\usepackage{xcolor}
\usepackage{graphicx}
\usepackage{soul}
\usepackage{listings}
\usepackage[scaled]{beramono}
\usepackage{algorithm}
\usepackage{algpseudocode}
\usepackage{mathtools}
\usepackage{booktabs}   %
\usepackage{subcaption} %
\usepackage[font=small,labelfont=bf]{caption}
\usepackage{amsmath}
\usepackage{amsthm}
\usepackage{comment}
\usepackage{threeparttable}
\usepackage[normalem]{ulem}
\usepackage{tabu}
\usepackage{qcircuit}
\usepackage{braket}
\usepackage{multirow}
\usepackage{pgfplots}
\pgfplotsset{compat=1.18}
\usepgfplotslibrary{groupplots}
\usepackage{wrapfig}
\input{macros}

\begin{document}

\date{}

\title{QTSS: A Preemptive Quantum Time-Sharing System}

\author{
{\rm Hongzheng Zhu$^1$, Zitai Xu$^1$, Junyi Liu$^1$, Ji Liu$^2$, Jason Nieh$^3$, Xiaodi Wu$^1$, Runzhou Tao$^1$}\\
$^1$University of Maryland \quad $^2$Argonne National Laboratory \quad $^3$Columbia University
}

\maketitle
\pagestyle{plain}

\input{sections/0_abstract}

\input{sections/1_intro}
\input{sections/2_background}
\input{sections/3_design}

\input{sections/4_implementation}
\input{sections/5_eval}

\input{sections/6_case_study}

\input{sections/6_related}
\input{sections/6_limitations}
\input{sections/7_conclusions}

\newpage
\bibliographystyle{plain}
\bibliography{ref,nieh}

\end{document}

%% file: macros.tex
\newcommand{\sys}{QTSS}

\newcommand{\cucomment}[1]{}

\definecolor{mygreen}{HTML}{467E7E}
\definecolor{mygray}{rgb}{0.5,0.5,0.5}
\definecolor{mycodegray}{rgb}{0.3,0.3,0.3}
\definecolor{myblue}{HTML}{144B7D}
\definecolor{myorange}{HTML}{B25A00}
\definecolor{mymauve}{rgb}{0.88, 0.69, 1.0}
\definecolor{applegreen}{rgb}{0.15, 0.55, 0.0}
\definecolor{mred}{rgb}{.80,.12,.30}
\definecolor{grey}{rgb}{0.5,0.5,0.5}
\definecolor{purple2}{rgb}{.75,0,.85}
\definecolor{pistachio}{rgb}{0.58, 0.77, 0.45}
\definecolor{steelblue}{rgb}{.10,.40,.85}
\definecolor{forestgreen}{rgb}{.0,.60,.0}
\definecolor{trz_color}{HTML}{4169e1}

\lstdefinestyle{myC}{
  language=C,
  backgroundcolor=\color{white},
  basicstyle=\linespread{1}\ttfamily\scriptsize\color{mycodegray},
  breakatwhitespace=false,
  breaklines=true,
  commentstyle=\itshape\color{mygreen!90},    %
  deletekeywords={...},
  escapeinside={<@}{@>},
  extendedchars=true,
  keepspaces=true,
  keywordstyle=\color{myblue!90},
  otherkeywords={uint, u64, asm},     
  deletekeywords={get,angle, gamma, invariant},
  emph = {uint,u64},
  emphstyle=\color{mred!90},%
  showspaces=false, 
  showstringspaces=false,
  showtabs=false, 
  stringstyle=\color{myorange!90},     %
  tabsize=1,
 morecomment=[f][\color{mred!70}][0]{@},
 morecomment=[f][\itshape\color{mygreen!90}][0]{//},
  moredelim=[is][\color{applegreen}]{/G!}{!G/},
  moredelim=[is][\color{mred!70}]{/R!}{!R/},
  moredelim=[is][\color{mred!70}\sout]{/R-}{-R/},
}

\lstdefinestyle{myPython}{
  language=Python,
  backgroundcolor=\color{white},
  basicstyle=\linespread{1}\ttfamily\scriptsize\color{mycodegray},
  breakatwhitespace=false,
  breaklines=true,
  commentstyle=\itshape\color{mygreen!90},
  keywordstyle=\color{mred!90},
  extendedchars=true,
  keepspaces=true, 
  emph = {range, len, append, isinstance},
  emphstyle=\color{myblue!90},%
  showspaces=false, 
  showstringspaces=false,
  showtabs=false, 
  stringstyle=\color{myorange!90},     %
  tabsize=1,
 morecomment=[f][\bfseries\color{mred!70}][0]{@},
 morecomment=[f][\bfseries\color{mygreen}][0]{//},
}

\lstdefinestyle{coq}{
  language=Caml,
  basicstyle=\linespread{1}\ttfamily\scriptsize\color{mycodegray},
  breakatwhitespace=false,       
  breaklines=true,                
  commentstyle=\itshape\color{mygreen!90},
  keywordstyle=\color{mred!90},
  stringstyle=\color{myorange!90},     %
  deletekeywords={rank},            
  keepspaces=true,   
  otherkeywords={uint, Function, Inductive, Definition, Fixpoint, Parameter},     
  deletekeywords={get, set,pi},
  morecomment=[s]{(*}{*)},
  emph = {add_spec, option, fst, snd, Some, None, let, when,  in,nil,exists,forall,and,match, with,then,if,end,else,pname,pbody,fname,rettype,fargs,fbody},
  emphstyle=\color{myblue!90},%
  tabsize=2,	                   %
  moredelim=[is][\ttfamily\color{applegreen}\sout]{/G-}{-G/},
  moredelim=[is][\ttfamily\color{myorange}]{@}{@},
}

\definecolor{dkgreen}{rgb}{0,0.6,0}
\definecolor{ltblue}{rgb}{0,0.4,0.4}
\definecolor{dkviolet}{rgb}{0.3,0,0.5}

%% file: sections/0_abstract.tex
\begin{abstract}
Quantum processors (QPUs) are shared as a cloud service because of their scarcity. Today's quantum cloud services let users share QPUs at a coarse-grained job level. Once a job starts, it holds the processor until all of its shots finish, causing low utilization and high waiting time. Existing multiprogramming compiler and system works aim to improve device utilization, but they still work at job level: a job still runs to completion and is not preemptible. We present the Quantum Time-Sharing System (\sys{}), a preemptive multitasking operating system for quantum computers that is co-designed with the QPU's control system. \sys{} compiles each program once into a relocatable executable without gate timing and binds a schedule when the process is placed, so one executable runs at every position of its shape that admits a valid schedule, even when gate durations differ between positions. The controller reloads only the regions whose programs change and context switches all regions at a common timeslice boundary. FIFO, round-robin, weighted fair queueing, and priority scheduling are interchangeable policies on this mechanism. On a 16-qubit control system, a context switch costs 0.7~ms on average. Under saturated load, round-robin with 100-shot timeslices cuts mean response time from run-to-completion's 14.6~s to 0.63~s, and FIFO cuts mean completion time from 15.6~s to 6.88~s. On a 156-qubit IBM Heron processor, we use a closed-loop simulation driven by real hardware measurements to extend these results to a full-size device, and measurements on that processor quantify the fidelity cost of sharing it in space.
\end{abstract}

%% file: sections/1_intro.tex
\section{Introduction}

Quantum processing units (QPUs) are scarce, and they are shared as a cloud service. A user submits a \emph{job}: a circuit and the number of times to run it. Each run is a \emph{shot}, and a job typically asks for thousands of them. The provider decides the order in which jobs start, for example by a fair-share formula across instances~\cite{ibm_fairshare}, but once a job starts it runs all of its shots to completion. The unit of scheduling is the job, and jobs are not preemptible. A short job that arrives behind a long one waits for all of the long job's shots. %

Classical systems solved this problem with preemptive scheduling, which depends on saving and restoring execution state. On today's hardware there is no mechanism to suspend a shot in flight and restore it later, because that would require storing an ephemeral quantum state. But nothing needs to be saved \emph{between} shots. Every shot begins from a freshly reset QPU and ends in a classical measurement record, so a job can be suspended after any shot and resumed later with its next shot. This observation appears in some existing works, including a patent filed by IBM~\cite{ibm_preempt_patent}, and HALO~\cite{ye2026halo} already splits a job's shots into batches. What limits how finely a scheduler can use it is the cost of each dispatch.

We measure a fixed cost of about one second each time a job is dispatched on IBM Quantum QPUs, independent of the number of shots (\S\ref{sec:setup}), while a typical shot takes a few hundred microseconds. %
With a dispatch cost a thousand times larger than a shot, short timeslices spend nearly all their time on dispatch.

This paper presents the Quantum Time-Sharing System (\sys{}), a preemptive multitasking operating system for quantum computers that supports fast dispatch by co-designing the compiler's output, the OS, and the device controller. Its name follows CTSS~\cite{corbato1962experimental}, which replaced batch processing on a scarce computer with time sharing among its users; \sys{} does the same for a QPU, switching between programs at shot boundaries. \sys{} makes three contributions.

\paragraph{1.~Relocatable executables.} A \sys{} program is transpiled for a region \emph{shape}, not for specific physical qubits, and is compiled once into a controller executable. Gate durations differ across a real device, so a schedule with fixed timestamps need not be valid at every placement. The \sys{} executable therefore holds the gate order and type but no times. For each position the process may occupy, \sys{} computes a schedule from that position's calibrated gate durations and at dispatch writes the schedule next to the unchanged executable (\S\ref{sec:relocatable}), as a loader fills in the table of position-independent code.

\paragraph{2.~A controller interface for incremental dispatch.} \sys{} runs its scheduler on the controller and loads programs per region. A submitted job becomes a \emph{process}. A process that stays in place between timeslices is not reloaded. When a process moves, a qubit's controller core's data is updated incrementally. All regions switch at a common boundary between shots (\S\ref{sec:design}). We implement this interface on RISC-Q~\cite{liu2025risc}, an open-source FPGA control system, adding incremental reloading and an optional second program slot per core that lets the next timeslice be loaded while the current one runs (\S\ref{sec:implementation}).

\paragraph{3.~Scheduling policies and their tradeoffs.} With millisecond dispatch, the choice of scheduling policy becomes a real one. \sys{} implements FIFO, round-robin, weighted fair queueing, and priority scheduling over the same mechanism, each in a few dozen lines. We quantify what each policy buys and costs: under saturated load on our controller, round-robin responds in 0.63~s against 6.14~s for FIFO, and completes jobs in 10.7~s against 6.88~s.

\medskip\noindent We evaluate \sys{} on two platforms. First, a 16-qubit controller on an RFSoC board executes the complete control path, from job arrival to pulses, and yields measured switching costs and end-to-end scheduling results. Second, on a 156-qubit IBM Heron QPU, we measure shot durations, the per-job dispatch cost, and the fidelity of programs that share the QPU in space, and run each scheduler in a closed-loop simulation driven by QPU timing: the scheduler chooses the circuits that run on the QPU, and their measured shot durations, with the controller's switching costs, advance its clock. %

Among prior systems, compiler-based multiprogramming~\cite{das2019case,liu2021qucloud,niu2023enabling,ohkura2022simultaneous,niu2022parallel} and QOS~\cite{giortamis2025qos} combine programs before submission and cannot react to arrivals. HyperQ~\cite{tao2025hyperq} shares a QPU at run time but holds it until every shot of a batch finishes, and HALO~\cite{ye2026halo} bounds the shots of a batch and requeues unfinished programs. Both dispatch every batch through a provider's job interface and pay its fixed cost each time, which bounds how small a batch can usefully be. %

%% file: sections/2_background.tex
\section{Background}

We give a brief background on quantum hardware; see \cite{nielsenchuang} and \cite{ding2022quantum} for more.

\paragraph{Quantum computers.}
The computational component of a quantum computer is the QPU. It has physical quantum bits, or qubits, connected in a topology described by a \textit{coupling map}, a graph whose nodes are qubits and whose edges are the links on which two-qubit gates can act; Figure~\ref{fig:partition_heron} shows the coupling map of the IBM Heron r2 QPU. It also has a basis gate set, analogous to an instruction set. Gates are not fixed electronic components: each is a physical operation, such as a microwave pulse, applied to the qubits. Gates and measurements are noisy, and an operation on one qubit can disturb the state of a nearby qubit, an effect called crosstalk.

Today's quantum computers follow a CPU--control\-ler--qubits control stack, both in commercial systems and in open-source hardware designs~\cite{stefanazzi2022qick, xu2023qubic, liu2025risc}. The CPU manages program submission and dispatch. The controller, often implemented on FPGAs or SoC-based platforms, implements a program's gates by generating precisely timed control pulses that drive the qubits.

\paragraph{Quantum programs.}
A quantum program is a circuit of gates that operate on qubits. To run, it must first be translated into a circuit that satisfies the QPU's gate set and coupling map. Following Qiskit~\cite{qiskit}, we call this step \emph{transpilation}; it is typically done on the user's own computer. We reserve \emph{compilation} for the later step that turns a transpiled circuit into the program that the controller executes. The user submits the transpiled circuit as a \textit{quantum job}, together with the number of times it should run. Each repetition is a \textit{shot}. Because results are probabilistic and noisy, jobs commonly request thousands of shots to estimate an output distribution.

Job execution involves four steps. First, a classical computer turns the transpiled circuit into a pulse schedule that the controller plays. Once the qubit mapping and calibration are fixed, the duration of each gate is known, so the control system determines in advance when each pulse starts and how long it lasts. Second, the system loads the schedule onto the controller. Third, the controller plays the pulses. Finally, the controller acquires the readout signals and converts them into a bitstring. The last two steps occur for every shot; the first two can be done once and reused across the shots of a job.

\paragraph{Shot timing and dispatch cost.}
Two timescales matter for scheduling. A shot is short: it consists of the
circuit's gates, tens of nanoseconds each, a readout of about 1--2~$\mu$s, and a
delay before the next shot that lets the qubits relax. On IBM Heron QPUs the
default delay is 250~$\mu$s, so a shot takes a few hundred microseconds
regardless of the program. IBM Nighthawk QPUs, equipped with dedicated fast-reset hardware, default to a 1~$\mu$s delay, so
their shots are dominated by the circuit itself and vary more between programs;
we note where our design choices depend on this difference. Dispatching a job,
in contrast, costs about a second on IBM Quantum QPUs, regardless of shot count
(\S\ref{sec:setup}). Laboratory control systems~\cite{stefanazzi2022qick,
xu2023qubic, liu2025risc} already load programs locally in milliseconds, but
they do not provide processes that share a device and move across it.

%% file: sections/3_design.tex
\section{Design}
\label{sec:design}

\sys{} co-designs the compiler's executable format, the OS runtime, and the
controller interface to support shot-boundary preemption at
millisecond timescales. We first describe the architecture and the path of a
job through it, and then the mechanisms that this path depends on.

\subsection{System Architecture}
\label{sec:arch}

\begin{figure}[t]
    \centering
    \includegraphics[width=\linewidth]{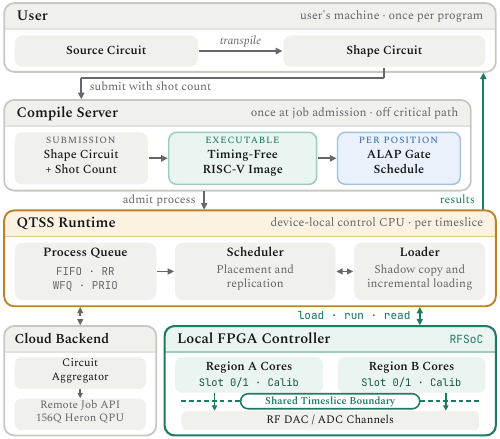}
    \caption{Architecture of \sys{}, showing schedule-separated compilation,
    device-local incremental dispatch across a shared timeslice boundary
    (with optional dual program slots per core), and the cloud aggregation
    fallback.}
    \label{fig:system_components}
\end{figure}

Figure~\ref{fig:system_components} shows the components of \sys{}: a compile
server, the runtime, which executes on the device's control CPU, and the
real-time controller that the runtime drives. We call the runtime and the
controller \emph{device-local}: they run on the control hardware attached to the
QPU, so dispatching work to the qubits does not pass through a remote job
interface. As in RISC-Q~\cite{liu2025risc}, the controller dedicates one small
processor, which we call a \emph{core}, to each qubit; a core has private memory
and runs the program that issues its qubit's pulses. A job passes through the
components in four steps.

\paragraph{Submission.}
A user transpiles a circuit once against the native gate set and coupling map of a
standard subgrid \emph{shape}, rather than fixed physical qubits, and submits it
with a requested shot count.

\paragraph{Preprocessing.}
Off the scheduling critical path, the compile server compiles each distinct
qubit program once into a timing-free executable, computes position-dependent data for
every candidate subgrid of that shape on the processor, and sends both to the
runtime.

\paragraph{Scheduling.}
The runtime admits the job as a quantum \emph{process}, caches its executables
and position-dependent data in memory, and adds it to a run queue. It schedules
processes in timeslices of $N$ shots: at each timeslice boundary, the scheduling
policy selects processes from the run queue, and the placer maps them (or
multiple concurrent instances of one process) onto disjoint subgrids.

\paragraph{Dispatch.}
The runtime invokes the local controller driver to update only the cores whose
assignments changed. All active subgrids then start together and run to a common timeslice
boundary,
and the runtime returns the completed bitstrings to users at the end of the
timeslice. Scheduling and dispatch repeat until every process accumulates its
requested shots or terminates early.

Submission and preprocessing happen once per job, but scheduling and dispatch
happen at every timeslice, so together they must cost a small fraction of a
timeslice. Three requirements follow, which the next three subsections address
in turn. First, the placer must be free to put a process on any subgrid of its
shape even though gate durations differ across the device. Section~\ref{sec:relocatable} therefore
separates the executable from its schedule. Second, a dispatch must be cheap enough.
Section~\ref{sec:control_stack} defines the controller interface that provides
this. Third, processes that share the QPU in space and alternate on the same
qubits in time need a unit of preemption and a rule for when regions switch.
Section~\ref{sec:process_abstraction} defines the process, the tiling of the
QPU, and the common timeslice boundary. With these mechanisms in place, choosing
which process runs next is a small policy module
(Section~\ref{sec:scheduling}).

When targeting cloud processors whose remote job APIs do not expose per-region
controller access, \sys{} uses a fallback driver that aggregates co-scheduled
circuits into composite jobs.

\subsection{Relocatable Executables}
\label{sec:relocatable}

Multiprogramming requires assigning a process to different regions on the QPU because which region is free is only known at runtime. Topological
isomorphism alone, however, does not make a pulse binary portable across a real
QPU. If gate start cycles are compiled as constants into a qubit program, that
binary is valid only where every corresponding gate has the exact same
calibrated duration. Physical devices often violate this condition. On the
156-qubit IBM Heron processor \texttt{ibm\_fez}, %
the native 2-qubit CZ gate takes 68~ns on 171 of 176 couplers, but five outliers take
76--88~ns. On the 120-qubit IBM Nighthawk processor \texttt{ibm\_chicago}, %
the variance is larger: CZ takes 68~ns on 72\% of
218 couplers, 88~ns on 22\%, and 48--148~ns on the remaining 6\%, a standard
deviation of 11.6~ns against 2.8~ns on \texttt{ibm\_fez}. A fixed-schedule binary
compiled for one subgrid would issue misaligned pulses on another, yet running
full compilation (\texttt{gcc}) per candidate placement scales poorly.

\sys{} therefore separates what a program does from where it runs. The
executable fixes the sequence of gates. Everything that depends on the
position---chiefly the \emph{gate schedule}, which says when each gate starts---goes into \emph{position-dependent data}, computed for every candidate
position at admission. The arrangement is analogous to position-independent
code, which reaches position-dependent values through a table that the loader
fills in.

\paragraph{Timing-free executable.}
The compile server compiles each distinct per-qubit program once into a
bare-metal RISC-V image. The image fixes the order and type of the gates but
contains no start times. It also names no physical coupler: a CZ gate is
written as ``CZ with my $k$-th neighbor in the region shape'' and is tied to a
physical coupler only at placement.

\begin{figure}[t]
    \centering
    \includegraphics[width=\columnwidth]{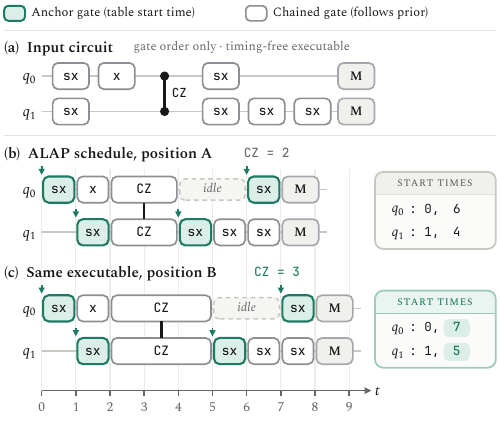}
    \caption{An example gate schedule. (a) The input circuit fixes only the
    order of gates. (b) Its as-late-as-possible schedule at a position where a
    single-qubit gate takes one time unit and the CZ two. Anchor gates read
    their start times from a per-qubit table; chained gates start when the
    previous gate on their qubit ends. (c) The same executable at a position
    where the CZ takes three units: the anchors are the same, and only their
    start times change.}
    \label{fig:alap_schedule}
\end{figure}

\paragraph{Position-dependent data.}
The central piece of the position-dependent data is the gate schedule. For
each candidate position, the compile server decides the gates' timing with Qiskit's
as-late-as-possible (ALAP) scheduling pass~\cite{qiskit}, with that
position's calibrated gate durations: a backward pass from the measurements to
the start of the shot places every gate as late as the gates after it allow.
Our contribution is how the resulting schedule is encoded, so that one
executable is valid at every position. The schedule is expressed per qubit
through two kinds of gates. An \emph{anchor gate} has an explicit start time,
which the program reads from a table of start times in the core's memory. A
\emph{chained gate} has none: the controller plays it the moment the previous
gate on its qubit ends, using RISC-Q's back-to-back pulse issue~\cite{liu2025risc}.
Only the start times of anchor gates therefore need to be loaded. A forward
pass over the scheduled gates, in time order, decides which gates are anchors
and checks, with measured per-gate costs, that the core can issue every gate
in time.

Figure~\ref{fig:alap_schedule}(b) shows how the forward pass assigns roles. It
visits the gates in order of start time and looks only at the previous gate on
the same qubit. A qubit's first gate has no previous gate and becomes an
anchor: $q_0$'s \texttt{sx} at time 0, and $q_1$'s \texttt{sx} at time 1, which
ALAP has delayed by one unit. A gate whose previous gate is a single-qubit gate
becomes chained: $q_0$'s \texttt{x}, the CZ on both of its qubits, and $q_1$'s
last two \texttt{sx}. This is safe because a single-qubit gate has only one
gate that depends on it, the next gate on its qubit, so ALAP places the two
back to back whatever their durations. A gate whose previous gate is a CZ
becomes an anchor. The CZ has two dependents, the next gates on both of its
qubits, and ALAP ends it when the earlier of the two starts. The other
qubit may then idle: $q_0$ waits two units, and its last \texttt{sx} gets the
start time 6. On $q_1$, the gate after the CZ starts at once, at time 4, but it
is still an anchor, because whether a gap follows a CZ depends on the
durations at the position. Each role depends only on the gate order, so the
executable is the same at every position. In (c), the CZ takes three units: the
pass assigns the same roles, and only the anchors' start times change, from 6
to 7 on $q_0$ and from 4 to 5 on $q_1$.

\subsection{Device-Local Controller Interface}
\label{sec:control_stack}

Running a single-instance 1,000-shot job in 100-shot timeslices requires ten
dispatches rather than one, making per-dispatch overhead decisive. On remote
cloud job interfaces, we fit a fixed cost of roughly 1~s per submitted job on
the tested workloads independent of shot count (Section~\ref{sec:setup}),
behind a remote service queue with no per-region load option. Open-source FPGA
controllers~\cite{stefanazzi2022qick, xu2023qubic, liu2025risc} provide local
cycle-accurate pulse generation, but do not offer the multi-tenant relocation
contract and per-region scheduling interface introduced here.

\paragraph{Resident calibration.}
No two qubits are identical, and their properties drift over time.
\emph{Calibration} is a set of experiments that measures each qubit and coupler
and tunes the pulses that implement its gates. It produces, for every qubit and
coupler, the pulse of each native gate (its waveform, length, amplitude, and
phase) and the parameters of the readout. IBM runs brief monitoring jobs about
once an hour and recalibrates the qubits and gates whose parameters have
drifted; on Heron processors, calibration takes under two hours per
day~\cite{ibm_calibration_jobs}. IBM's calibration timestamp, which it updates whenever a calibration
occurs, confirms this: for \texttt{ibm\_fez} it changed at least 115 times in
three days, a median of 24 minutes apart. Gate durations
change far more rarely. Over two years of daily samples, the CZ durations of
\texttt{ibm\_fez} changed on three days: once for all 176 couplers, and twice for one or two
couplers.
Those of \texttt{ibm\_chicago} changed only in the first week after it came
online. Calibration thus changes pulse parameters minutes to hours
apart, orders of magnitude longer than a timeslice, and changes the gate
durations that gate schedules depend on only every few months.
\sys{}
therefore installs the calibrated pulses only when the calibration changes, and
keeps their parameters in a fixed region at the top of each core's memory that
all programs reference, so calibration data can be skipped for each program load. 

\paragraph{Incremental reload.}
Each qubit controller core is an independent load target, and the runtime tracks which
executable and position-dependent data reside on each core. A process that
stays on the same subgrid across timeslices incurs no reload; a process placed
onto cores that already hold its executable rewrites only its position-dependent
data. Switching one region leaves resident programs on other regions untouched.
When a core does need new contents, the runtime still avoids rewriting what is
already there. It keeps a shadow copy of each core's memory, the words it last
wrote to that core, and compares every word to be loaded against it; only words
that differ are written. A new program thus costs only the words in which it
differs from the core's current contents, and the same holds for
position-dependent data, whose start times often coincide between positions.

\paragraph{Single-slot and optional two-slot switching.}
The runtime drives the controller via three primitives: \emph{load} writes
changed images, position-dependent data, and per-core parameters (such as shot count);
\emph{run} releases active cores on a common clock edge; and \emph{read}
retrieves shot counts, bitstrings, and timestamps.

In the baseline \emph{single-slot} build, each core holds one program slot, so
\emph{load} and \emph{read} run between consecutive timeslices (0.7~ms on
average on our controller, Section~\ref{sec:eval_proto}). An optional \emph{two-slot} hardware build
doubles per-core memory so the control CPU can load the next timeslice into the
inactive slot while the current timeslice executes. 
With two slots the runtime decides one
timeslice ahead: while timeslice $t$ runs, $t{+}1$ is already chosen and loaded. A job that arrives during $t$
therefore first runs in $t{+}2$, and a job stopped during $t$ is dropped from
$t{+}2$ on; shots of it already armed in $t{+}1$ still execute and their
results are discarded. Relative to the single-slot build, an arrival or a stop
takes effect up to one timeslice later.

\paragraph{Controller watchdog.}
All regions share a timeslice boundary, so a faulty process that stalls its cores
would hold every other process at that boundary. To keep one stalled process
from blocking the others, \sys{} sets a watchdog to $1.5\times$ the timeslice's
scheduled duration. On
expiry, the runtime resets the cores, reads back and credits the results of
every region whose cores finished, keeps the stalled process's completed shots,
and reports that process as failed. The other processes lose nothing and
continue at the next timeslice.

\subsection{Processes, Space Sharing, and Timeslice Boundary}
\label{sec:process_abstraction}
\label{sec:space_sharing}

\paragraph{Quantum process abstraction.}
Today's hardware provides no mechanism to suspend an in-flight shot and restore
its state later, whereas each shot starts from qubits reset to $\ket{0}$ and
produces a classical bitstring. \sys{} therefore preempts only at shot
boundaries. A process holds a job's executables, position-dependent data, a shot
counter, an intermediate bitstring buffer, active subgrid mappings, and
scheduling metadata (weight or priority). Inter-shot reset is intended to
isolate sequential processes on the same qubits. On IBM hardware, alternating
programs with proper reset on the same qubits did not change their output error.

\begin{figure}[t]
    \centering
    \includegraphics[width=\linewidth]{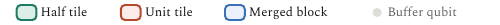}\\[2pt]
    \begin{subfigure}[b]{0.55\linewidth}
        \centering
        \includegraphics[height=1.45in]{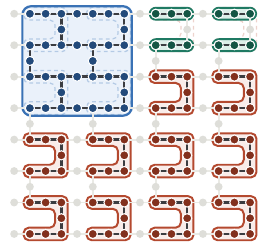}
        \caption{IBM Heron r2}
        \label{fig:partition_heron}
    \end{subfigure}\hfill
    \begin{subfigure}[b]{0.43\linewidth}
        \centering
        \includegraphics[height=1.45in]{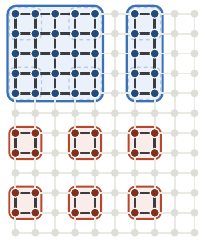}
        \caption{IBM Nighthawk r2}
        \label{fig:partition_nighthawk}
    \end{subfigure}
    \caption{Regions on two IBM processors. (a) Heron r2 holds 16 reverse-C
    tiles (red) in a $4\times 4$ arrangement. (b) Nighthawk r2 holds twelve $2\times 2$ tiles (red) separated by padding
    rows and columns. A program takes the smallest region that fits it: a half
    tile (green, Heron only), one tile, or a block of adjacent ones
    (blue), which takes in the qubits between them. }
    \label{fig:partition}
\end{figure}

\paragraph{Tiled space sharing and replication.}
\sys{} adopts the grid-based spatial partitioning of HyperQ~\cite{tao2025hyperq},
building regions from a tile that repeats across the topology
(Figure~\ref{fig:partition}). Each program takes the smallest region that holds
its qubits, so regions of different sizes share the QPU in
the same timeslice, and the placer chooses where each one goes at every
timeslice. Adjacent regions leave unused buffer qubits between them, a design
choice intended to reduce inter-region
crosstalk at the cost of fewer allocatable qubits; Section~\ref{sec:eval_e2e}
reports output error under spatial
placement and co-execution. Because shots within a job are independent, \sys{}
also supports \emph{intra-process replication}: when queued processes do not
fill the grid, the placer can run multiple concurrent instances of the same
process on distinct idle subgrids in one timeslice.

\paragraph{Shared synchronous timeslice boundary.}
All co-scheduled regions start on the same clock cycle and reach each
timeslice boundary together, so the placer reassigns the whole QPU at once.
\sys{} delimits a timeslice in one of two ways.

\emph{Shot-count timeslices.} Every process runs the same $N$ shots, and all
regions synchronize at one hardware barrier each shot, which pads shorter
circuits to the longest co-scheduled shot. On Heron-class hardware a fixed
250~$\mu$s relaxation delay dominates every shot, so the shot lengths of
different programs are close and the padding is small. A shot-count timeslice is fully determined when
it is chosen, so the two-slot runtime can commit the next timeslice while the
current one runs (Section~\ref{sec:control_stack}).

\emph{Time-based timeslices.} On devices with fast active reset, such as IBM
Nighthawk with its 1~$\mu$s delay between shots,
gate and readout durations dominate and shot lengths differ by up to $8\times$
across our controller's workload, so a common per-shot barrier would leave cores
idle (Section~\ref{sec:fastshot}).
For such devices a timeslice
is a target duration $T$, and each process runs as many shots as fit in it.
Each process synchronizes only its own qubits at each shot and runs its shots
back to back, so a process with shorter shots completes more of them. 
\sys{} fixes the timeslice's end $E$ as
the whole number of shots of the longest co-scheduled program closest to $T$,
and gives every other process the shots that complete by $E$, so each region
idles for less than one of its own shots before the switch. Shot counts are
thus known when the timeslice is chosen, as with shot-count timeslices. 
Regions still switch together; dynamic circuits with unpredictable shot time and 
fully asynchronous switching remain future work.

\subsection{Preemptive Scheduling Policies}
\label{sec:scheduling}

With millisecond timeslice dispatch, scheduling policies reduce to compact
modules over the run queue and subgrid placer using $N$-shot quanta ($N=100$ by
default on Heron, Section~\ref{sec:eval_proto}). Alongside a sequential
job-level run-to-completion baseline (\emph{RTC}), \sys{} implements four
policies:

\paragraph{FIFO.}
\emph{FIFO} serves processes in arrival order without preempting unfinished
processes for newer arrivals, packing multiple concurrent instances of the
head-of-line process across free subgrids before filling leftover space with
later processes.

\paragraph{Round Robin (RR).}
\emph{RR} dequeues runnable processes from the head of the queue for one
$N$-shot timeslice, rotates unfinished processes to the tail, and makes extra
round-robin passes to fill remaining subgrids with additional instances.

\paragraph{Weighted Fair Queueing (WFQ).}
\emph{WFQ}~\cite{demers1989analysis} tracks each process's virtual finishing
time (VFT), advancing VFT by service divided by weight $w_j$ (new arrivals start
at the minimum active VFT), and packs processes and extra instances in order of
minimum VFT.

\paragraph{Priority (PRIO).}
\emph{PRIO} schedules higher-priority tiers strictly ahead of lower tiers using
\emph{FIFO} packing within each tier, preempting lower tiers upon a
high-priority arrival at the next available timeslice boundary subject to the
dispatch pipeline of Section~\ref{sec:control_stack}.

%% file: sections/4_implementation.tex
\section{Implementation}
\label{sec:implementation}

We implemented \sys{} across two backends with the same scheduling
policies and process model. The first realizes the device-local control stack on
a Xilinx ZCU216 RFSoC board extending RISC-Q~\cite{liu2025risc}, driving the
board's high-speed RF data converters with no QPU attached
(Section~\ref{sec:eval_proto}). The second executes aggregated co-scheduled
circuits on a physical 156-qubit IBM Quantum Heron r2 QPU via Qiskit Runtime to
measure spatial co-execution output error and device timing at scale
(Section~\ref{sec:eval_e2e}).

Upstream RISC-Q provides a per-qubit RV32I soft-core SoC with private memory,
timed pulse queues, and RF gate/readout channels, its kernel compiler, a
14-qubit 500~MHz build of record, and Python host scripts that write core
memories word-by-word and start all cores via one global reset bit. On top of
RISC-Q, we added a 16-qubit 430~MHz hardware build, an optional two-slot memory
 (521 lines of SpinalHDL), a C host driver (\texttt{fastmmio.c},
420 lines of C) with incremental core reloading and resident
calibration support, and the \sys{} compile server, schedule-separated executable
format, and ARM runtime daemon.

\subsection{16-Qubit RFSoC Controller Stack}
\label{sec:impl_proto}

\paragraph{16-qubit SoC at 430~MHz.}
The ZCU216 integrates a quad-core Arm Cortex-A53 running Linux, FPGA logic, and
16 RF DAC and ADC channels. We configured 16 RV32I cores (32~KB private memory
per slot, 32-entry timed queues) modeling two reverse-C Heron subgrids from
Figure~\ref{fig:partition_heron}. %

\paragraph{Compile server and C timeslice driver.}
A 16-core AMD Ryzen 9 9950X server (128 GB RAM) compiles up to 16 submitted jobs concurrently
using RISC-Q's compiler and gcc, generates position-dependent data and queue-fit masks,
and sends them over the network to the \sys{} daemon on the Cortex-A53.

On the Cortex-A53, \texttt{fastmmio.c} performs single-word AXI
transfers at 27~MB/s without Python interpreter overhead. In single-slot mode,
one C call diffs target assignments against a host shadow copy, writes only
changed program words, writes the position-dependent data of the chosen position, sets run
parameters, releases the run mask, waits for completion, and reads back shot
results and record timestamps. 

\subsection{IBM Quantum Cloud Backend}
\label{sec:impl_ibm}

The cloud backend is written in Python~3.12 with Qiskit~v2.3.1 targeting the
156-qubit IBM Heron r2 QPU (\texttt{ibm\_fez}). Because the remote API exposes
no controller state, our backend constructs one composite
circuit for each selected aggregate via constant-time qubit-table lookup per
gate, without transpiling
the composite circuit again. Each shot of the composite job runs one shot of every
co-scheduled process in lockstep; however,
every submitted job still pays the provider's roughly 1~s fitted fixed per-job
cost on the tested workloads (Section~\ref{sec:setup}).

%% file: sections/5_eval.tex
\section{Evaluation}
\label{sec:eval}

\subsection{Experimental Setup}
We evaluate the performance of \sys{} at two scales, 16 qubits and 156 qubits. 
The 16-qubit result comes from direct measurement on the controller, while the 156 qubit result  
comes from a closed-loop simulation of scheduling
for large-scale QPUs driven by real IBM QPU time. The controller has
16 qubit-control channels and drives real data converters without a QPU attached.
It measures the classical path that \sys{} changes. The 156-qubit IBM Heron r2
processor supplies physical measurements, but its remote interface does not expose
our local dispatch mechanism. Table~\ref{tab:platforms} states this division;
Section~\ref{sec:limitations} discusses the resulting scope of the evaluation.
\label{sec:setup}

\begin{table}[t]
    \small
    \centering
    \begin{tabular}{@{}l@{\hspace{.4em}}c@{\hspace{.4em}}c@{}}
        \toprule
        & Local Controller & IBM Quantum \\
        \midrule
        Platform scale & 16 qubits & 156 qubits \\
        Scheduler performance & Measured & Closed-loop simulation \\
        Shot execution time & Measured & Estimated from QPU \\
        Output distributions & Not measurable & Measured \\
        \midrule
        Circuits & 29 (small) & 49 (small, medium) \\
        Qubits per circuit & 2--10 & 2--27 \\
        Mean inter-arrival (s): & & \\
        \quad sparse / dense / saturated & 2.0 / 0.5 / 0 & 0.5 / 0.1 / 0 \\
        \bottomrule
    \end{tabular}
    \caption{Evidence supplied by each platform (top) and the QASMBench workload it runs (bottom).}
    \label{tab:platforms}
\end{table}

\paragraph{Direct measurement of 16 qubits.}

The controller runs the whole path of a job on real control hardware: submission to
the compile server, preprocessing, admission on the controller, scheduling, loading,
and pulse firing. 
The gate time used for gate schedules is taken from \texttt{ibm\_fez}.

\paragraph{Closed-loop simulation at 156 qubits.}
Since cloud platforms have their proprietary control stack, we cannot
deploy \sys{} end to end on a utility-scale QPU. We instead evaluate each scheduler in a
\emph{closed-loop simulation} whose clock is advanced by shot times measured on the QPU.
At each step, the scheduler under test selects the programs of the next timeslice,
an \emph{aggregate}. We construct the aggregate's combined circuit and execute it on
IBM Quantum hardware, and its measured shot time advances the simulated clock on
which the scheduler makes its next decision. The loop is closed in both directions:
the scheduler determines which circuits run on the hardware, and the hardware
determines how long they take. An aggregate holds a single program for the RTC
baseline and the programs grouped by the respective policy for HyperQ and \sys{}.
Each aggregate is executed four times at each of 1000, 2000, 3000, and 4000 shots,
and we fit its execution time as a function of shot count. The per-shot component is
the shot time that advances the clock. The fixed component is about 1~s per submitted
job, independent of the shot count. 

The simulated clock charges every job of every system this 1~s before its
first shot, which is conservative for \sys{}: the controller admits a job 0.14~s
after its submission. Every dispatch is charged what the controller's loader would write for it at
156 qubits, from a model fitted on the controller's switches: 63~$\mu$s per switch,
3.8~$\mu$s per running core, 4.3~$\mu$s per loaded core, and 37~ns per byte written. Under saturation a dispatch then costs 8.0~ms on average under RR,
8.1~ms under WFQ, 2.2~ms under FIFO, 4.6~ms under HyperQ, and 0.9~ms under RTC. On the controller, the model is within 5\% of the measured switch cost for saturated RR and WFQ.
The charge is conservative by assuming all cores are loaded sequentially and one
program slot per core; parallel loading on multiple boards or a second slot (\S\ref{sec:fastshot})
would lower it.
A program's fidelity is computed over all runs of all aggregates in which it
appears, which captures the effect of co-scheduling while averaging out hardware noise.

\paragraph{Workloads.}
We use QASMBench~\cite{qasmbench} circuits and assign each job a shot count
uniformly sampled from 1,000 to 7,000. Sparse and dense traces use Poisson arrivals;
in the saturated trace all jobs arrive together. Table~\ref{tab:platforms} gives
the platform-specific workloads. 

\paragraph{Policies and controls.}
We evaluate \sys{} with FIFO, RR, and WFQ using 100-shot timeslices,
and separately evaluate differentiated weights and PRIO at 156 qubits
(\S\ref{sec:eval_e2e}); the workload gives every job the same priority,
under which PRIO coincides with FIFO. The baseline labeled
\emph{RTC} models job-level run-to-completion: one job occupies the QPU until its
shots finish, representing today's cloud model. HyperQ~\cite{tao2025hyperq} adds spatial sharing without
preemption. \sys{} can also fill idle regions with concurrent instances of the
same process. 

\paragraph{Metrics.}
\label{sec:metrics}
Response time is submission to the start of the first shot; completion time is submission to
the end of the last requested shot. Throughput is completed jobs per unit time, and
utilization is the share of qubit-time occupied while jobs are running. We report
service deviation from an ideal generalized processor sharing scheduler with
infinitesimal slices and perfect fairness~\cite{parekh1993gps}, both in shots and
as a normalized percentage. Smaller deviation means better fairness. Physical
output error is the Hellinger distance~\cite{hellinger1909} between a program's
measured output distribution and its ideal distribution, a standard measure in
quantum computing that Qiskit provides~\cite{qiskit_hellinger_distance}. The
distance lies between zero and one;
zero denotes equal distributions and lower is better.

\subsection{End-to-End Results}
\label{sec:eval_e2e}

We first compare the policies end to end: on the controller, where every cost of the
control path is measured, and at 156 qubits in the closed-loop simulation, which adds
fairness, output fidelity, and service differentiation.

\begin{table}[t]
    \small
    \centering
    \begin{tabular}{@{}c@{\hspace{.3em}}l@{\hspace{.3em}}r@{\hspace{.2em}}r@{\hspace{.4em}}r@{\hspace{.1em}}r@{\hspace{.4em}}r@{\hspace{.1em}}r@{\hspace{.3em}}r@{}}
        \hline
        & & \multicolumn{2}{c}{Response} & \multicolumn{2}{c}{Completion} & \multicolumn{2}{c}{Throughput} & Util. \\
        Scenario & System & (s) & vs RTC & (s) & vs RTC & Jobs/s & vs RTC & \% \\
        \hline
 \multirow{5}{*}{sparse} & RTC & 0.79 & 1.0x & 1.84 & 1.0x & 0.53 & 1.0x & 26 \\
  & HyperQ & 0.45 & 1.8x & 1.50 & 1.2x & 0.53 & 1.0x & 28 \\
  & FIFO & 0.23 & 3.4x & 0.72 & 2.6x & 0.53 & 1.0x & 56 \\
  & RR & 0.15 & 5.4x & 0.76 & 2.4x & 0.53 & 1.0x & 56 \\
  & WFQ & 0.14 & 5.5x & 0.77 & 2.4x & 0.53 & 1.0x & 56 \\
 \hline
 \multirow{5}{*}{dense} & RTC & 7.70 & 1.0x & 8.74 & 1.0x & 0.95 & 1.0x & 26 \\
  & HyperQ & 1.60 & 4.8x & 2.66 & 3.3x & 1.57 & 1.6x & 44 \\
  & FIFO & 1.33 & 5.8x & 1.88 & 4.6x & 1.74 & 1.8x & 57 \\
  & RR & 0.18 & 42x & 2.75 & 3.2x & 1.71 & 1.8x & 57 \\
  & WFQ & 0.17 & 45x & 2.86 & 3.1x & 1.71 & 1.8x & 57 \\
 \hline
 \multirow{5}{*}{saturated} & RTC & 14.6 & 1.0x & 15.6 & 1.0x & 0.97 & 1.0x & 26 \\
  & HyperQ & 5.77 & 2.5x & 6.83 & 2.3x & 1.96 & 2.0x & 53 \\
  & FIFO & 6.14 & 2.4x & 6.88 & 2.3x & 2.13 & 2.2x & 57 \\
  & RR & 0.63 & 23x & 10.7 & 1.5x & 2.07 & 2.1x & 57 \\
  & WFQ & 0.55 & 27x & 10.8 & 1.5x & 2.07 & 2.1x & 57 \\
 \hline
    \end{tabular}
    \caption{Controller measurements with Heron-style timing: a 250~$\mu$s delay between shots, one program slot per core, and 100-shot timeslices. Times are seconds; RTC denotes job-level run-to-completion policy. Ratios are computed from unrounded values.}

    \label{tab:board}
\end{table}

\paragraph{Results at 16 qubits.}
Table~\ref{tab:board} compares the policies. All of them preprocess at submission
and run on the same local control stack, so the RTC and HyperQ rows are local
policy baselines, not measurements of remote service latency. 
Sparse throughput is arrival-limited and equal across all policies.

The results also show the responsiveness and completion tradeoff enabled by time slicing. Under saturated arrivals,
FIFO responds in 6.14~s and completes in 6.88~s on average; RR responds in 0.63~s
but completes in 10.7~s. WFQ gives a similar tradeoff, at 0.55~s and 10.8~s.
Serving waiting jobs earlier spreads service across more jobs and can delay their
completion. 

Compared with HyperQ, which also shares the QPU in space and serves jobs in FIFO
order, \sys{} differs in three ways. The obvious one is time slicing: \sys{} takes
jobs off the cores between timeslices. Two are subtler. First, \sys{} runs extra
copies of a job in regions that would otherwise sit idle (replication). Second,
\sys{} revisits its placement at every timeslice boundary when there are queued 
jobs and empty space on the QPU, whereas HyperQ, which
never preempts, revisits it only when a job finishes: its jobs run until the one
with the fewest remaining shots is done, and a job that arrives in the meantime
waits even if the QPU has room for it.

The latter two differences distinguish \sys{} FIFO from HyperQ. They shorten
completion 2.1-fold in the sparse scenario and 1.4-fold in the dense one,
because the copies fill regions that would otherwise sit idle; under saturation
HyperQ already fills those regions with other jobs, and FIFO adds only 9\%
throughput. FIFO also halves sparse response, from 0.45 to 0.23~s. In the
sparse scenario, a job waits 0.31~s on average after reaching the controller
under HyperQ and 0.10~s under FIFO. About two thirds of HyperQ's waiting time passes 
while the QPU has enough free regions for the waiting job. Under saturation, RR against HyperQ cuts
response 9-fold and lengthens completion 1.6-fold, without losing throughput.
The dense scenario shows a milder tradeoff.

\begin{table*}[t]
    \small
    \centering
    \begin{tabular}{@{\hspace{0em}}c@{\hspace{.5em}}c@{\hspace{0em}}r@{\hspace{.5em}}rr@{\hspace{.5em}}rr@{\hspace{.5em}}rr@{\hspace{.5em}}rr@{\hspace{.5em}}rr@{\hspace{.5em}}rr@{\hspace{0em}}r@{\hspace{0em}}}\hline
          Scenario & System & \multicolumn{2}{c}{Response} & \multicolumn{2}{c}{Completion} & \multicolumn{2}{c}{Shot Fairness}  & \multicolumn{2}{c}{\% Fairness} & \multicolumn{2}{c}{Throughput} & \multicolumn{2}{c}{Utilization} & \multicolumn{2}{c}{HD}\\
          & & Time(s) & vs RTC & Time(s) & vs RTC & Shots & vs RTC & \% & vs RTC & Jobs/s & vs RTC & \% & vs RTC & & vs RTC
            \\\hline
 \multirow{5}{*}{sparse} &RTC& 14.4 & 1.0x & 15.4 & 1.0x & 4745 & 1.0x & 100.0 & 1.0x & 1.0 & 1.0x & 6.8 & 1.0x & 0.17 & 1.0x \\
 &HyperQ&  1.4 & 10.2x & 2.6 & 5.9x & 3947 & 1.2x & 100.0 & 1.0x & 1.9 & 1.9x & 13.1 & 1.9x & 0.22 & .8x\\
 &FIFO& 1.0 & 14.3x & 1.1 & 13.5x & 667 & 7.1x & 23.2 & 4.3x & 2.0 & 2.0x & 40.9 & 6.1x & 0.24 & .7x \\
 &RR& 1.0 & 14.3x & 1.1 & 13.5x & 667 & 7.1x & 23.2 & 4.3x & 2.0 & 2.0x & 40.9 & 6.1x & 0.24 & .7x \\
 &WFQ& 1.0 & 14.3x & 1.1 & 13.5x & 667 & 7.1x & 23.2 & 4.3x & 2.0 & 2.0x & 40.9 & 6.1x & 0.24 & .7x\\
 \hline

 \hline
 \multirow{5}{*}{dense} &RTC& 24.0 & 1.0x & 25.0 & 1.0x & 5355 & 1.0x & 100.0 & 1.0x & 1.0 & 1.0x & 6.8 & 1.0x & 0.17 & 1.0x\\
 & HyperQ & 1.9 & 12.6x & 3.3 & 7.5x & 2950 & 1.8x & 100.0 & 1.0x & 5.9 & 5.9x & 40.7 & 6.0x & 0.22 & .8x\\
 &FIFO&  2.1 & 11.3x & 2.4 & 10.3x & 4200 & 1.3x & 100.0 & 1.0x & 6.3 & 6.3x & 45.1 & 6.7x & 0.24 & .7x\\
 &RR& 1.0 & 22.9x & 2.8 & 8.9x & 1007 & 5.3x & 22.9 & 4.4x & 6.1 & 6.1x & 49.3 & 7.3x & 0.23 & .7x\\
 &WFQ& 1.0 & 23.1x & 3.0 & 8.2x & 457 & 11.7x & 19.9 & 5.0x & 6.0 & 6.0x & 49.3 & 7.3x & 0.23 & .7x \\
 \hline

 \multirow{5}{*}{saturated} &RTC& 26.4 & 1.0x & 27.4 & 1.0x & 5686 & 1.0x & 100.0 & 1.0x & 1.0 & 1.0x & 6.8 & 1.0x & 0.17 & 1.0x\\
 &HyperQ & 3.3 & 7.9x & 4.7 & 5.9x & 4293 & 1.3x & 100.0 & 1.0x & 6.9 & 6.9x & 47.8 & 7.1x & 0.21 & .8x\\
 &FIFO& 4.2 & 6.3x & 4.5 & 6.1x & 6106 & 0.9x & 100.0 & 1.0x & 7.7 & 7.7x & 55.9 & 8.3x & 0.24 & .7x\\
 &RR& 1.1 & 24.5x & 7.0 & 3.9x & 336 & 16.9x & 6.7 & 15.0x & 6.0 & 6.0x & 50.2 & 7.4x & 0.22 & .8x\\
 &WFQ& 1.1 & 24.3x & 7.2 & 3.8x & 146 & 38.9x & 8.3 & 12.0x & 5.9 & 5.9x & 48.9 & 7.2x & 0.22 & .8x\\
 \hline
    \end{tabular}
\caption{Closed-loop simulation results on the 156-qubit workload, with measured Hellinger distances (HD) in the final columns. Timing, fairness, throughput, and utilization are simulation outputs. Lower is better except for throughput and utilization. Ratios are RTC/system for latency, deviation, and HD, and system/RTC for throughput and utilization. An HD ratio below one means more output error than RTC, not improved fidelity. Ratios are computed from unrounded values.}
    \label{tab:latency}

\end{table*}

\paragraph{Results at 156 qubits.}
Table~\ref{tab:latency} separates scheduling metrics on the simulated clock from the measured
distances in its final columns.
RR and WFQ reach mean response times of 1.0--1.1~s, bottlenecked by the per-job charge.
Under saturation, their 1.1~s response compares with HyperQ's
3.3~s, while their 7.0--7.2~s completion times exceed HyperQ's 4.7~s. 
In the sparse case,
\sys{}'s completion time is 1.1~s versus HyperQ's 2.6~s, approximately a 2.3-fold
improvement.

The largest throughput and utilization ratios in the table are 7.7 and 8.3, both
FIFO's, which rarely loads a program. Under saturation RR and WFQ load programs at
almost every dispatch and complete fewer jobs per second than HyperQ (6.0 and
5.9 against 6.9); in the dense scenario they complete slightly more (6.1 and 6.0
against 5.9). 
(In the sparse scenario RR and WFQ make FIFO's choices.)

Under saturation, the maximum shot-service deviation is 5,686 for the job-level
baseline and 4,293 for HyperQ, compared with 336 for RR and 146 for WFQ.
The corresponding percentage deviations are 100\%, 100\%, 6.7\%, and 8.3\%.
WFQ has the smaller shot deviation but the larger percentage because a long job
sets the former and the shortest job the latter.

\paragraph{Output fidelity.}
The final columns of Table~\ref{tab:latency} compare each program's measured output
distribution with its ideal distribution by Hellinger distance (\S\ref{sec:metrics}).
Ideal distributions come from classical statevector simulation and are available for the 29 small
circuits, so the distances do not cover all 49 workloads. The mean distance is 0.17
for programs transpiled for and run alone on the whole QPU, 0.21--0.22 under HyperQ, and
0.22--0.24 under \sys{}. 

\begin{table}[t]
    \small
    \centering
    \begin{tabular}{@{}lrr@{}}
        \toprule
        & \sys{}'s & Transpiled for \\
        Positions & executable & the position \\
        \midrule
        Best position & 0.155 ($-0.006$) & 0.148 ($-0.013$) \\
        Best quarter & 0.174 ($+0.013$) & 0.166 ($+0.005$) \\
        Worst quarter & 0.317 ($+0.156$) & 0.283 ($+0.122$) \\
        Worst position & 0.451 ($+0.290$) & 0.398 ($+0.237$) \\
        All positions & 0.231 ($+0.070$) & 0.213 ($+0.052$) \\
        \midrule
        Alone & \multicolumn{2}{c}{0.161} \\
        \bottomrule
    \end{tabular}
    \caption{Output error by position on \texttt{ibm\_fez} in one batch: mean Hellinger
    distance of the 29 programs, with the difference to alone in parentheses. The alone number is slightly different from that in Table~\ref{tab:latency} because this experiment is on a different day.}
    \label{tab:position}
\end{table}

\paragraph{Sources of the fidelity drop.}
The fidelity gap to programs run alone mainly comes from where a program is placed and from which
qubits it uses inside its region, while co-execution is a much smaller effect. To
separate these causes, we ran each of the 29 programs at every position. Each
aggregate holds copies of one program at non-overlapping positions. Each position ran two
executables: the one \sys{} uses, transpiled once for the shape without the device's
error rates, and one transpiled for that position with the calibration data of its
qubits.

Table~\ref{tab:position} shows both effects. Programs run alone reach 0.161, and
\sys{}'s executable averaged over all positions 0.231, a gap of 0.070. 
Position explains most of it: down the rows, the same executable goes
from 0.155 at a program's best position, as good as alone, to 0.317 in its worst
quarter of positions. The choice of qubits inside the
region explains a smaller part: across the columns, transpiling for the position
lowers every row.
We did not measure observable fidelity drop caused by neighboring programs. 
The match with alone at the best position is measured while
copies of the program occupy the neighboring regions. 

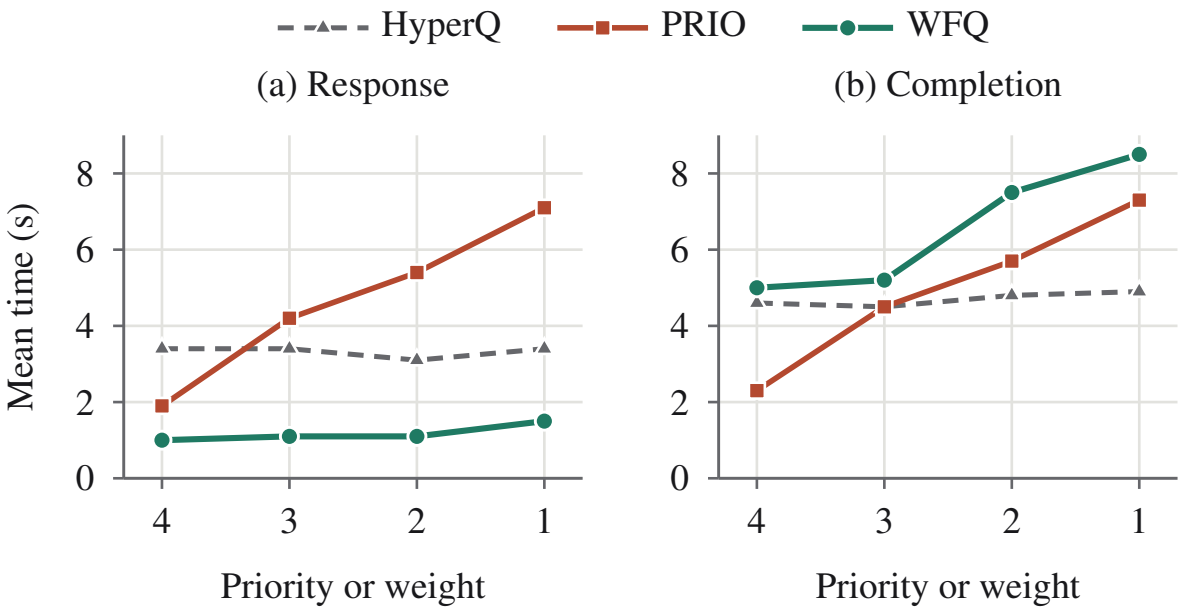
\begin{figure}[t]
    \centering
    \definecolor{tlInk}{HTML}{18181B}\definecolor{tlMuted}{HTML}{66676B}\definecolor{tlRule}{HTML}{E2E2DE}
    \definecolor{tlTeal}{HTML}{1F7A63}\definecolor{tlBrick}{HTML}{B4492F}
    \begin{tikzpicture}
        \begin{groupplot}[group style={group size=2 by 1, horizontal sep=0.9cm, ylabels at=edge left},
            width=0.545\linewidth, height=3.85cm,
            axis x line*=bottom, axis y line*=left,
            axis line style={color=tlMuted, line width=0.55pt},
            xminorticks=false, yminorticks=false, tick align=outside, major tick length=2pt,
            tick style={color=tlMuted, line width=0.5pt},
            tick label style={font=\scriptsize, text=tlInk},
            label style={font=\scriptsize, text=tlInk},
            xlabel style={at={(axis description cs:0.5,-0.22)}, anchor=north},
            title style={font=\scriptsize, text=tlInk, yshift=-0.8ex},
            xmin=0.7, xmax=4.3, xtick={1,2,3,4}, xticklabels={4,3,2,1},
            ymin=0, ymax=9, ytick={0,2,4,6,8}, grid=major, grid style={color=tlRule, line width=0.5pt},
            xlabel={Priority or weight}, ylabel={Mean time (s)}]
        \nextgroupplot[title={(a) Response},
            legend style={font=\scriptsize, text=tlInk, draw=none, fill=none, at={(1.12,1.20)}, anchor=south, legend columns=3,
                /tikz/every even column/.append style={column sep=8pt}},
            legend entries={HyperQ, PRIO, WFQ}]
            \addplot[color=tlMuted, densely dashed, line width=0.95pt, mark=triangle*, mark size=1.95pt,
                mark options={solid, fill=tlMuted, draw=white, line width=0.5pt}] coordinates {(1,3.4) (2,3.4) (3,3.1) (4,3.4)};
            \addplot[color=tlBrick, line width=1.05pt, mark=square*, mark size=1.5pt,
                mark options={fill=tlBrick, draw=white, line width=0.5pt}] coordinates {(1,1.9) (2,4.2) (3,5.4) (4,7.1)};
            \addplot[color=tlTeal, line width=1.15pt, mark=*, mark size=1.7pt,
                mark options={fill=tlTeal, draw=white, line width=0.55pt}] coordinates {(1,1.0) (2,1.1) (3,1.1) (4,1.5)};
        \nextgroupplot[title={(b) Completion}]
            \addplot[color=tlMuted, densely dashed, line width=0.95pt, mark=triangle*, mark size=1.95pt,
                mark options={solid, fill=tlMuted, draw=white, line width=0.5pt}] coordinates {(1,4.6) (2,4.5) (3,4.8) (4,4.9)};
            \addplot[color=tlBrick, line width=1.05pt, mark=square*, mark size=1.5pt,
                mark options={fill=tlBrick, draw=white, line width=0.5pt}] coordinates {(1,2.3) (2,4.5) (3,5.7) (4,7.3)};
            \addplot[color=tlTeal, line width=1.15pt, mark=*, mark size=1.7pt,
                mark options={fill=tlTeal, draw=white, line width=0.55pt}] coordinates {(1,5.0) (2,5.2) (3,7.5) (4,8.5)};
        \end{groupplot}
    \end{tikzpicture}
    \caption{Service differentiation under saturated arrivals: mean response and completion
    time of each priority (PRIO) or weight (WFQ) class on the simulated clock, with the
    charges of Table~\ref{tab:latency}. HyperQ ignores the class.}
    \label{fig:priority}
\end{figure}

\paragraph{Service differentiation.}
We assign weights or priorities of 4, 3, 2, and 1 uniformly across the same
49 circuits and use saturated arrivals. Figure~\ref{fig:priority} shows the mean
response and completion time of each class on the simulated clock. HyperQ cannot
tell the classes apart: all four respond in 3.1--3.4~s and complete in 4.5--4.9~s, while PRIO orders the classes strictly.
Priority-4 jobs respond in 1.9~s and complete in 2.3~s, half of HyperQ's time.
Low-priority jobs pay for this and finish later than under HyperQ. WFQ completion
is not inversely proportional to weight: once high-weight jobs finish, low-weight
jobs share the QPU with fewer others and run faster.

\subsection{Component-Level Results}
\label{sec:eval_proto}

On the controller we then ask where the time goes: what the control path adds once
per job, before its first shot, and once per timeslice, between the pulses of
consecutive timeslices. Because the per-timeslice cost is paid at every switch, we
next ask how long a timeslice should be.
Finally we check that a program plays the right pulses wherever it is placed.

\begin{figure}[t]
    \centering
    \definecolor{tlInk}{HTML}{18181B}\definecolor{tlMuted}{HTML}{66676B}\definecolor{tlRule}{HTML}{E2E2DE}
    \definecolor{cA}{HTML}{1F7A63}\definecolor{cB}{HTML}{D39B2A}\definecolor{cC}{HTML}{8A9A2B}\definecolor{cD}{HTML}{4A6EAF}
    \definecolor{cE}{HTML}{1F7A63}\definecolor{cF}{HTML}{D39B2A}\definecolor{cG}{HTML}{B4492F}
    \begin{tikzpicture}
        \begin{groupplot}[group style={group size=1 by 2, vertical sep=1.95cm},
            scale only axis, width=0.74\linewidth, xbar stacked, /pgf/bar width=7.5pt, xmin=0,
            tick label style={font=\scriptsize, text=tlInk}, label style={font=\scriptsize, text=tlInk},
            title style={font=\scriptsize, text=tlInk, yshift=9pt},
            axis x line*=bottom, axis y line*=left,
            x axis line style={color=tlMuted, line width=0.55pt},
            y axis line style={draw=none}, ytick style={draw=none}, xtick style={color=tlMuted, line width=0.5pt},
            xmajorgrids, grid style={color=tlRule, line width=0.5pt}, y dir=reverse, area legend,
            legend style={font=\scriptsize, text=tlMuted, draw=none, fill=none, at={(0.5,1.02)}, anchor=south, legend columns=-1,
                /tikz/every even column/.append style={column sep=6pt}},
            legend image code/.code={\draw[#1, draw=none, rounded corners=1.2pt] (0cm,-0.07cm) rectangle (0.20cm,0.10cm);}]
            \nextgroupplot[height=0.55cm, xmax=150, ymin=0.4, ymax=1.6, ytick={1}, yticklabels={one job},
                title={(a) Submission to admission, once per job}, xlabel={Time (ms)}]
            \addplot[fill=cA, draw=white, line width=0.6pt] coordinates {(75.4,1)};
            \addplot[fill=cB, draw=white, line width=0.6pt] coordinates {(4.8,1)};
            \addplot[fill=cC, draw=white, line width=0.6pt] coordinates {(12.2,1)};
            \addplot[fill=cD, draw=white, line width=0.6pt] coordinates {(42.8,1)};
            \legend{\texttt{gcc}, Position schedules, Other, Sending}
            \node[anchor=west, font=\scriptsize, text=tlInk, fill=white, inner xsep=1.5pt, inner ysep=0.6pt] at (axis cs:135.2,1) {135};
            \nextgroupplot[height=1.35cm, xmax=3, ymin=0.4, ymax=3.6, ytick={1,2,3}, yticklabels={RR, WFQ, FIFO},
                title={(b) Between two timeslices, saturated}, xlabel={Time (ms)}]
            \addplot[fill=cE, draw=white, line width=0.6pt] coordinates {(0.588,1) (0.584,2) (0.034,3)};
            \addplot[fill=cF, draw=white, line width=0.6pt] coordinates {(0.050,1) (0.050,2) (0.050,3)};
            \addplot[fill=cG, draw=white, line width=0.6pt] coordinates {(0.064,1) (0.065,2) (0.046,3)};
            \legend{Writing programs, Reading results, Other}
            \node[anchor=west, font=\scriptsize, text=tlInk, fill=white, inner xsep=1.5pt, inner ysep=0.6pt] at (axis cs:0.702,1) {0.70};
            \node[anchor=west, font=\scriptsize, text=tlInk, fill=white, inner xsep=1.5pt, inner ysep=0.6pt] at (axis cs:0.699,2) {0.70};
            \node[anchor=west, font=\scriptsize, text=tlInk, fill=white, inner xsep=1.5pt, inner ysep=0.6pt] at (axis cs:0.130,3) {0.13};
            \draw[tlInk, line width=0.8pt] (axis cs:2.60,0.68) -- (axis cs:2.60,1.32);
            \draw[tlInk, line width=0.8pt] (axis cs:2.65,1.68) -- (axis cs:2.65,2.32);
            \draw[tlInk, line width=0.8pt] (axis cs:1.21,2.68) -- (axis cs:1.21,3.32);
            \node[anchor=west, font=\scriptsize, text=tlMuted, fill=white, inner xsep=1.5pt, inner ysep=0.6pt] at (axis cs:1.23,3) {99th percentile};
        \end{groupplot}
    \end{tikzpicture}
    \caption{Where the time goes on the controller (means). (a) From a job's submission to its admission
    on the controller, for jobs that arrive one at a time. (b) Between the pulses of two consecutive
    100-shot timeslices; the tick marks the 99th percentile.}
    \label{fig:costs}
\end{figure}
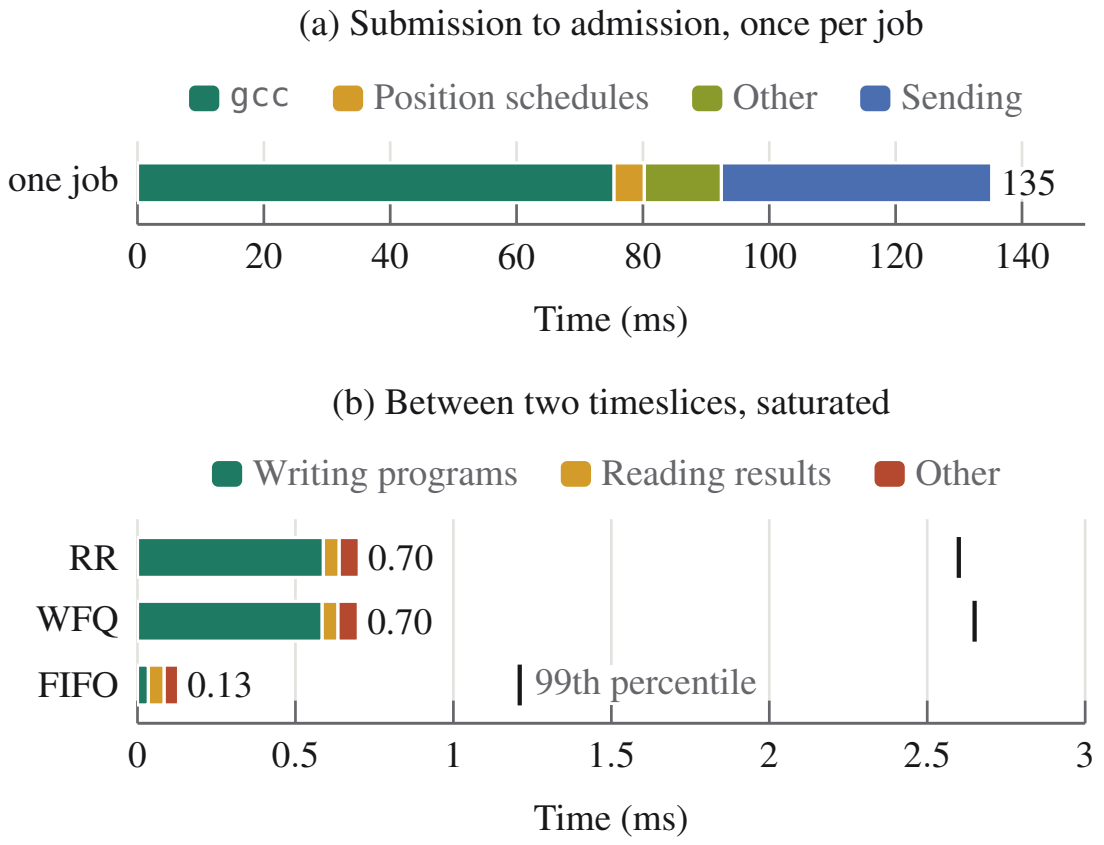

\paragraph{Cost of Preprocessing.}
Because times are taken at the client, response and completion include the path
before a job's first shot, which Figure~\ref{fig:costs}(a) breaks down. On average, a job is
admitted on the controller about 0.14~s after its submission. \texttt{gcc}
accounts for more than half of that, and computing a schedule for every candidate
position adds 5~ms. This path is most of the 0.14--0.15~s response of RR and WFQ in
the sparse scenario, and a small part of the times under load. When all 29 jobs arrive
together they compete for the server's cores, and a job's programs are ready a
median of 0.43~s after submission.

\paragraph{Cost of context switching.}
For the reported Heron-style timing, a 250~$\mu$s relaxation delay per shot alone
accounts for 25~ms in a 100-shot slice. Figure~\ref{fig:costs}(b) shows what the controller adds between the pulses of two
consecutive timeslices. Under RR and WFQ it is 0.70~ms on average, 2.5\% of the
period, and writing the programs of the next timeslice is 0.59~ms of it. FIFO
rarely changes the programs on the cores and averages 0.13~ms. The 99th percentile
is 2.6~ms for RR. The cost motivates short timeslices, but it is not free, and it
is a larger share of the period on a faster device, which we evaluate in \S\ref{sec:fastshot}.

\paragraph{Timeslice length sweep.}
We choose 100-shot timeslices from the one-slot curve of Figure~\ref{fig:switch_sweep}(a) (\S\ref{sec:fastshot}), measured under RR with all 29 circuits waiting from the start. The cost between two timeslices is fixed, so short timeslices pay it often: it takes 33\% of the time at 5 shots, 20\% at 10, and 11\% at 20, against 2.5\% at 100. At 10 shots, throughput is 18\% lower than at 100 shots and mean completion time is 23\% longer. At 100 shots a longer timeslice could recover at most the remaining 2.5\%, while response time grows with the timeslice.

\paragraph{Pulse validation.}
We check what a program plays in
cycle-accurate RTL simulation of the same design, driven by the same compile server,
runtime, and loader. Every output pulse sample is compared, in every 2.33~ns cycle, with
a reference built from the scheduler's output for the position the runtime chose. We replay
the first 40 timeslices in the saturated, RR benchmark. All pulse output from the RTL simulation matches the reference.
These checks show that the controller plays the correct position-dependent gate schedule with correct calibration data.

%% file: sections/6_case_study.tex
\subsection{Case Studies}
We conduct two case studies. The first one evaluates the effectiveness of \sys{}'s fast response using probabilistic workloads with early termination. The second evaluates how \sys{} handles fast and non-uniform shot lengths.
\subsubsection{Probabilistic Workloads}
\label{sec:Shor}

Many quantum programs are probabilistic: a run can be recognized as successful
from its measurement results, and the program then needs no more shots. In Shor's
algorithm~\cite{shor1994algorithms} each shot yields a candidate that a classical
check accepts or rejects, HHL~\cite{harrow2009quantum_nature} post-selects on a
measurement outcome, and quantum walks~\cite{aharonov2001quantum} are stochastic by
construction. How many shots such a program needs is not known when it is submitted.
A job interface makes the user guess: the job runs all the shots it asked for, and
looking at the results earlier means submitting smaller jobs and paying the fixed
dispatch cost for each. \sys{} returns results after every timeslice, so the user can check them at that granularity and stop the
job as soon as it succeeds, and time sharing lets such a job start early instead of
waiting behind long jobs.

\paragraph{Workload model.}
We simulate this behavior at 156 qubits in the same closed-loop simulation, with a probabilistic stopping rule; we do not
decide success from the measured outputs. Six QASMBench circuits stand for
probabilistic jobs: \textit{hhl\_n7}, \textit{quantumwalks\_n2},
\textit{linearsolver\_n3}, \textit{lpn\_n5}, \textit{shor\_n5}, and
\textit{simon\_n6}, with success probabilities $P$ per 100 shots of 0.01,
0.05, 0.1, 0.9, 0.5, and 0.9, estimated from the workloads.
The six jobs are interleaved with the 49 regular jobs, and all arrive together.

Under \sys{}, a check after each 100-shot
timeslice succeeds with probability $P$ and ends the job, which gives geometrically
distributed stopping times. RTC and HyperQ cannot stop a job, so there the user
requests the expected number of shots, $100/P$, checks the result when the job
finishes, and resubmits the job if the check fails. 

\paragraph{Results.}
Table~\ref{tab:prob_performance} shows that \sys{} achieves substantial performance improvements for probabilistic workloads, with all schedulers completing the probabilistic jobs more than eight times sooner than run-to-completion.
The gains are most pronounced for RR and WFQ, which benefit from two related factors: fine-grained timeslicing enables early termination at timeslice granularity, avoiding unnecessary shots; and time-sharing provides better responsiveness so that probabilistic workloads run sooner rather than waiting behind head-of-line jobs as in RTC, HyperQ, and FIFO.
The average completion time of regular workloads slightly increases compared to Table~\ref{tab:latency} because of more jobs, but regular workloads still achieve comparable results to the non-probabilistic case.

\begin{table}[t]
    \centering
    \small
    \begin{tabular}{@{}lrrr@{}}
        \toprule
        & Shots run by & \multicolumn{2}{c}{Mean completion (s)} \\
        System & prob.\ jobs & Prob.\ jobs & Regular jobs \\
        \midrule
        RTC    & 20,400 & 40.7 & 30.3 \\
        HyperQ & 20,400 & 6.1  & 4.9 \\
        FIFO   & 16,400 & 4.9  & 4.9 \\
        WFQ    & 14,100 & 4.5  & 7.8 \\
        RR     & 13,300 & 4.5  & 7.7 \\
        \bottomrule
    \end{tabular}
    \caption{Six probabilistic jobs among the 49 regular jobs, in the closed-loop simulation. The probabilistic
    jobs need 13,300 shots to succeed; systems that cannot stop a job early run more.
    Times carry the charges of Table~\ref{tab:latency}.}
    \label{tab:prob_performance}
\end{table}

\subsubsection{Fast, Non-uniform Shots}
\label{sec:fastshot}
With fast active reset, Nighthawk-class QPUs cut the delay between shots from
250~$\mu$s to 1~$\mu$s, so shots are short and differ in length. A one-slot controller
then pays the switching cost more often and pads more at the per-shot barrier. We
evaluate \sys{}'s two remedies, a second program slot (\S\ref{sec:control_stack}) and
time-based timeslices (\S\ref{sec:space_sharing}), on the controller with a 1~$\mu$s delay.

\begin{figure}[t]
    \centering
    \definecolor{tlInk}{HTML}{18181B}\definecolor{tlMuted}{HTML}{66676B}\definecolor{tlRule}{HTML}{E2E2DE}
    \definecolor{tlTeal}{HTML}{1F7A63}\definecolor{tlBrick}{HTML}{B4492F}
    \begin{tikzpicture}
        \begin{groupplot}[group style={group size=2 by 1, horizontal sep=0.9cm, ylabels at=edge left},
            width=0.545\linewidth, height=4.15cm, xmode=log, log ticks with fixed point,
            axis x line*=bottom, axis y line*=left,
            axis line style={color=tlMuted, line width=0.55pt},
            xminorticks=false, yminorticks=false, tick align=outside, major tick length=2pt,
            tick style={color=tlMuted, line width=0.5pt},
            tick label style={font=\scriptsize, text=tlInk},
            label style={font=\scriptsize, text=tlInk},
            xlabel style={at={(axis description cs:0.5,-0.22)}, anchor=north},
            title style={font=\scriptsize, text=tlInk, yshift=-0.8ex},
            ymin=0, ymax=100, ytick={0,25,50,75,100}, grid=major, grid style={color=tlRule, line width=0.5pt},
            xlabel={Timeslice (shots)}, ylabel={Time between timeslices (\%)}]
        \nextgroupplot[title={(a) 250~$\mu$s repetition delay}, xmin=4, xmax=125, xtick={5,10,20,100},
            legend style={font=\scriptsize, text=tlInk, draw=none, fill=none, at={(1.12,1.20)}, anchor=south, legend columns=2,
                /tikz/every even column/.append style={column sep=10pt}},
            legend entries={One slot, Two slots}]
            \addplot[color=tlBrick, line width=1.05pt, mark=square*, mark size=1.5pt,
                mark options={fill=tlBrick, draw=white, line width=0.5pt}] coordinates {(5,33.0) (10,19.8) (20,11.0) (100,2.45)};
            \addplot[color=tlTeal, line width=1.15pt, mark=*, mark size=1.7pt,
                mark options={fill=tlTeal, draw=white, line width=0.55pt}] coordinates {(5,5.05) (10,0.03) (20,0.0) (100,0.0)};
            \draw[densely dashed, tlMuted, line width=0.65pt] (axis cs:10,0) -- (axis cs:10,100);
        \nextgroupplot[title={(b) 1~$\mu$s repetition delay}, xmin=8, xmax=1250, xtick={10,100,1000}]
            \addplot[color=tlBrick, line width=1.05pt, mark=square*, mark size=1.5pt,
                mark options={fill=tlBrick, draw=white, line width=0.5pt}] coordinates {(10,83.6) (100,34.7) (200,23.5) (300,16.8) (500,10.2) (1000,6.1)};
            \addplot[color=tlTeal, line width=1.15pt, mark=*, mark size=1.7pt,
                mark options={fill=tlTeal, draw=white, line width=0.55pt}] coordinates {(10,79.9) (100,7.6) (200,1.0) (300,0.48) (500,0.20) (1000,0.0)};
            \draw[densely dashed, tlMuted, line width=0.65pt] (axis cs:300,0) -- (axis cs:300,100);
        \end{groupplot}
    \end{tikzpicture}
    \caption{Share of the time that passes between consecutive timeslices, with
    one program slot per core and with two, under RR with shot-count timeslices and all 29
    circuits waiting from the start. The dashed lines mark the timeslice from which the two-slot share stays under 1\%.}
    \label{fig:switch_sweep}
\end{figure}
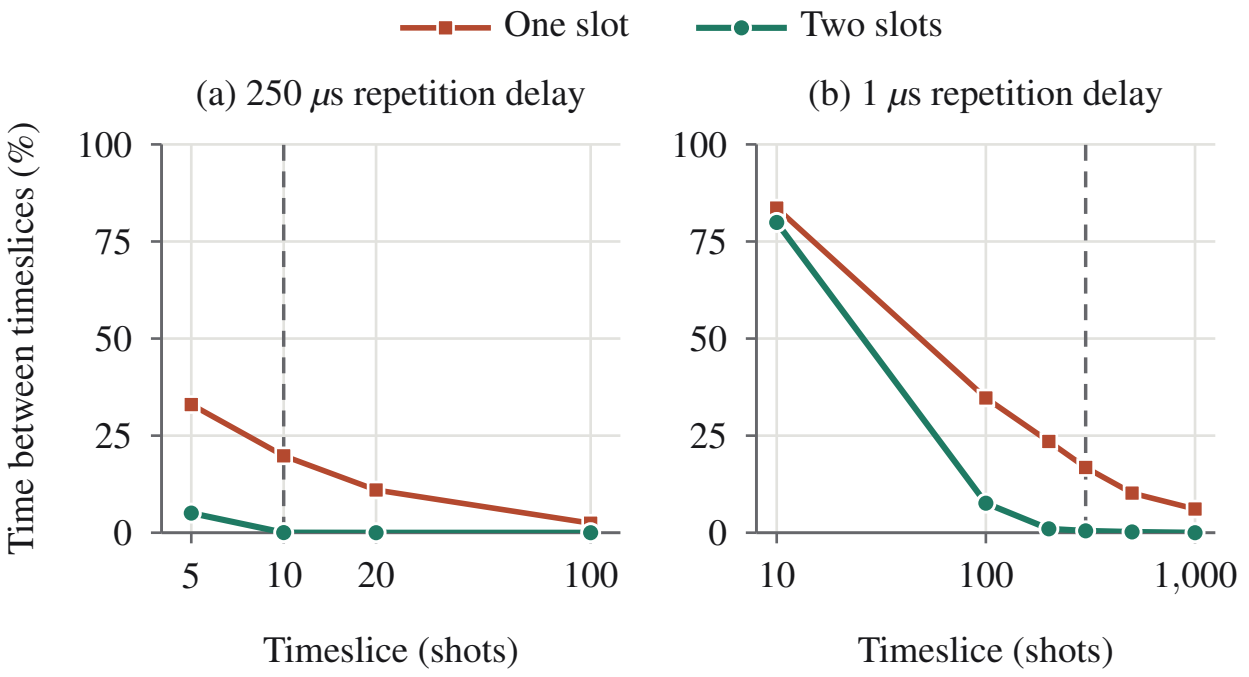

\paragraph{Loading while a timeslice runs.}
With a 1~$\mu$s delay, a shot takes 6.5 to 52~$\mu$s and a 100-shot timeslice holds
about 1.2~ms of pulses, against a one-slot switch of 0.7~ms under RR (\S\ref{sec:eval_proto}). Figure~\ref{fig:switch_sweep} compares
1- and 2-slot builds with all 29 circuits of the workload
waiting from the start. With one slot, the share of time between timeslices at 100 shots
is 2.5\% at 250~$\mu$s but 35\% at 1~$\mu$s. With two slots, the runtime writes the next
timeslice while the current one plays, and a switch costs only the hardware's 116~ns whenever
the writes finish before the running timeslice ends. The share stays below 1\% once a
timeslice holds about 3~ms of pulses: from 10 shots at 250~$\mu$s and from 300
shots at 1~$\mu$s. Below that, the writes take
longer than the timeslice they overlap. 

\begin{table}[t]
    \small
    \centering
    \begin{tabular}{@{}l@{\hspace{.5em}}l@{\hspace{.6em}}r@{\hspace{.6em}}r@{\hspace{.6em}}r@{\hspace{.8em}}r@{\hspace{.5em}}r@{\hspace{.5em}}r@{}}
        \toprule
        & & & \multicolumn{2}{c}{Mean (ms)} & \multicolumn{3}{c}{Outside shots (\%)} \\
        Slots & Timeslices & Jobs/s & Resp. & Compl. & Total & Switch & Align \\
        \midrule
        One & Shot-count & 39.5 & 44 & 570 & 31.3 & 17.1 & 14.2 \\
        One & Time-based & 44.0 & 37 & 404 & 24.2 & 21.6 & 2.6 \\
        Two & Shot-count & 47.3 & 38 & 479 & 17.5 & 0.5 & 17.0 \\
        Two & Time-based & 55.4 & 32 & 330 & 3.4 & 0.1 & 3.3 \\
        \bottomrule
    \end{tabular}
    \caption{Fast shot results (1~$\mu$s delay between shots): RR, all 29
    circuits in queue from the start so preprocessing time is excluded. Shot-count timeslices use 300 shots, time-based timeslices uses 3.5~ms. }
    \label{tab:fastshot}
\end{table}

\paragraph{Combining the mechanisms.}
Table~\ref{tab:fastshot} compares the two mechanisms at a 1~$\mu$s delay. Core time outside shots is either switching between timeslices or
alignment, in which a core waits for a longer co-scheduled shot or for the common end
of the timeslice. With one slot and shot-count timeslices, 31\% of core time is outside
shots, because the shots of this workload last from 6.5 to 52~$\mu$s. The second slot
removes the switching and time-based timeslices the alignment; together they leave
3.4\% and raise throughput by 40\%. Time-based timeslices shorten the mean time to a
job's last shot more than they raise throughput, because a job with short shots runs more of them per
timeslice and leaves earlier.

%% file: sections/6_related.tex
\section{Related Work}

\paragraph{Sharing a QPU among programs.}
Das et al.~\cite{das2019case} proposed combining several programs into one executable before submission, and later work~\cite{liu2021qucloud,niu2023enabling,ohkura2022simultaneous,niu2022parallel} improves mapping and crosstalk-aware placement for such combined circuits; QOS~\cite{giortamis2025qos} likewise compiles together the program fragments that run together. These approaches fix the mix at compile time, so a new arrival requires recompilation. HyperQ~\cite{tao2025hyperq}, from which \sys{} takes its region-based placement, transpiles programs independently for virtual machines of fixed shapes and packs them at run time, but runs each batch to completion through the provider's job interface. FLAMENCO~\cite{zhao2026flamenco} generates multiple region-bound versions per program offline and selects non-conflicting versions at run time, without preemption. HALO~\cite{ye2026halo} places the programs of a batch jointly, runs each batch for a bounded number of shots, and requeues unfinished programs; its unit of scheduling remains a batch merged into one circuit and submitted as one cloud job, after a layout search that the authors report typically completes within a minute. Bisicchia et al.~\cite{bisicchia2026maximizing} combine queued circuits into one composite circuit per scheduling cycle, optionally replicating a circuit, and split a job's shots across several QPUs, again as cloud jobs that run to completion. \sys{} addresses the layer below: a program is compiled once into one relocatable executable rather than one per region, the set of running programs can change at any timeslice boundary, and a change costs milliseconds on the device's own controller. HALO's batch selection could serve as a \sys{} policy.

\paragraph{Preemption at shot boundaries.}
That a quantum job can be interrupted between shots and its remaining shots run later is described in an IBM patent~\cite{ibm_preempt_patent}, and QONTEXTS~\cite{kumar2025qontexts} splits a job's shots across several contexts with distinct co-running programs to limit crosstalk attacks. Our contribution is the mechanism that makes switching cheap enough to use every few tens of milliseconds, with an implementation on a real control stack and a measurement of what the resulting policies gain and cost. IBM Quantum's fair-share scheduler and sessions~\cite{ibm_fairshare,ibm_execution_modes} operate on whole jobs: a session gives one user exclusive access and can leave the QPU idle while only that user's classical code runs, whereas \sys{} interleaves other processes at shot granularity.

\paragraph{Quantum control systems.}
Open control systems such as QICK~\cite{stefanazzi2022qick}, QubiC~\cite{xu2023qubic}, and RISC-Q~\cite{liu2025risc} generate pulses on FPGAs and load programs locally, so separating compilation from loading is routine in a laboratory, but they provide no multi-tenant scheduling interface. QNodeOS~\cite{delledonne2025qnodeos} multitasks applications on a quantum network node with a priority-based non-preemptive scheduler, because short quantum memory lifetimes make halting and storing quantum states undesirable. \sys{} targets gate-model QPUs whose shots start from reset; it builds on RISC-Q and adds schedules bound per position, incremental loading for regions that change, a common start for a chosen subset of cores, and a device-local scheduler.

%% file: sections/6_limitations.tex
\section{Discussion}
\label{sec:limitations}

\paragraph{Scope of the evaluation.}
Providers do not let us replace their control stack, so our controller emits pulses at its converters but drives no quantum device. Switching costs and scheduling results on the controller are therefore measured, while results at 156 qubits come from a closed-loop simulation, whose clock is advanced by shot durations measured on the IBM QPU and the controller's switching costs. Fidelity is measured on IBM hardware under IBM's control stack. 

\paragraph{Fidelity cost of sharing.}
Programs placed by \sys{} show a larger Hellinger distance to the ideal output than the same programs transpiled for and run alone on the whole QPU, 0.22--0.24 against 0.17. The cost mainly comes from qubit quality of different QPU regions and we measure no observable effect of neighboring programs with padding qubits. 
Noise-aware placement remains future work.

\paragraph{Fault tolerance.}
The two premises of \sys{} carry over from the physical circuits we evaluate to error-corrected devices. A logical program also starts every shot from reset and ends it in measurement, so it can be preempted between shots without saving quantum state; and logical qubits are patches on a two-dimensional device~\cite{fowler2012surface}, which can be allocated by region~\cite{wakizaka2025ftqcmp}. A logical shot spans many error-correction cycles and is far longer than the shots we measure. Run-to-completion then delays short jobs for longer, which strengthens the case for preemption, but the shot also becomes a coarser unit of preemption. \sys{}'s executables assume a gate schedule fixed before execution; real-time decoding with feedback, and resources shared between programs such as magic-state factories, remain future work.

%% file: sections/7_conclusions.tex
\section{Conclusions}

Quantum jobs can be preempted between shots without saving quantum state; what makes fine-grained scheduling unattractive is the fixed cost of each dispatch. \sys{} avoids repeating work on each dispatch by compiling programs into relocatable executables whose schedules are bound per position, and by a controller interface that does not reload program images already in place and switches all regions at a common timeslice boundary. On a 16-qubit controller a context switch takes under a millisecond on average instead of the second we measure per job on current cloud QPUs, which makes round-robin, weighted fair queueing, and priority scheduling practical.